\documentclass[11pt,letterpaper]{article}
\usepackage[utf8]{inputenc}
\DeclareUnicodeCharacter{03B8}{\circ}
\usepackage{graphicx}
\usepackage{float}
\usepackage{scalerel}
\usepackage{amsmath}
\usepackage{booktabs}
\usepackage{tabu}
\usepackage{graphicx}
\usepackage{caption}
\usepackage{subcaption}
\usepackage{cite}
\usepackage{secdot}
\usepackage[margin=0.8in]{geometry}
\usepackage{amssymb}
\usepackage{url}
\usepackage[colorlinks = true,
            linkcolor = blue,
            urlcolor  = blue,
            citecolor = blue,
            anchorcolor = blue]{hyperref}\usepackage{ragged2e}
\usepackage{algorithm2e}
\usepackage[affil-it]{authblk}
\usepackage{abstract}

\usepackage[nodisplayskipstretch]{setspace}
\providecommand{\keywords}[1]
{
  \small	
  \textbf{\textit{Keywords---}} #1
}
\begin{document} 
\title{\Large{\textbf{Neutrino Masses and Mixing in $A_5$ Modular Flavor Model with 
 Inverse Seesaw 
 \vspace{-0.45em}}}}

\author{
H. Bora$^{1,2} \footnote{
\textit{Corresponding author: }
\href{mailto:hrishi@tezu.ernet.in}{hrishibora1997@gmail.com}
}$  
and Ng.K. Francis$^2$
}

  \affil{$^1$\normalsize  Department of Physics, University of Science and Technology Meghalaya, Baridua-793101, India }
\affil{\vspace{-1.05em}$^2$\normalsize{School of Physical Sciences, Jawaharlal Nehru University, New Delhi-110067, India}}

\date{\vspace{-5ex}}
\maketitle
\begin{center}
\textbf{\large{Abstract}}\\
\justify
We present a detailed study of neutrino masses and lepton mixing in the framework of modular $A_5$ flavor symmetry framework incorporating the inverse seesaw mechanism. The construction of the weight-2 quintet modular forms of level 5 in terms of Dedekind eta-functions, providing the modular structure required to describe the flavor dependent Yukawa couplings. The inverse seesaw mechanism naturally accounts for small active neutrino masses, while permitting an extended neutral fermion sector. We investigate the phenomenologically viability of the model through a numerical analysis, taking into account the current $3\sigma$ ranges of the neutrino oscillation data and the cosmological constraint on the sum of neutrino masses. We show that our numerical results reproduce the observed neutrino mixing parameters in the normal mass ordering with a minimum chi-square value of $\chi_{\min}^{2}\simeq 1.48$. We further test the dependence of the neutrino mixing observables and the Dirac CP-violating phase on the complex modulus parameter \(\tau\). Finally, we discuss implications of the model for neutrinoless double beta decay and study the correlation between the effective Majorana mass $\lvert m_{ee}\rvert$ and the lightest active neutrino mass. 
\end{center}


\hspace{-1.9em} PACS numbers: 12.60.-i, 14.60.Pq, 14.60.St
\newpage
\section{Introduction}
\label{sec:intro} 
The observation of neutrino oscillations has demonstrated that neutrinos are massive with non-zero masses and that the mixing of leptonic flavors differs greatly from that of the quark sector. Although the Standard Model (SM) is very successful, the origin of neutrino masses, the pattern of lepton mixing and the structure behind the fermion mass hierarchies remain open questions in particle physics. In particular the large mixing angles observed in the lepton sector suggest the possibility of an underlying flavor symmetry which governs the structure of the lepton mass matrices. In this context, discrete non-Abelian flavor symmetries have attracted much attention as a viable way to understand the observed pattern of neutrino masses and mixing \cite{altarelli2010discrete, king2013neutrino, ma2000permutation, lam2008unique, bora2024majorana, barman2024neutrino, king2014neutrino}.

Among the different approaches in flavor model building, discrete groups $A_4$, $S_4$ and $A_5$ have been widely explored. Such symmetries offer a systematic way to construct predictive lepton mass matrices and to explore correlations among neutrino mixing parameters. Traditionally such models employ additional scalar fields, called flavons, whose vacuum expectation values break the flavor symmetry and set the structure of the Yukawa couplings. However, reaching the desired vacuum alignment requires a complicated scalar sector and additional assumptions in general. Another approach is offered by modular flavor symmetry, where the Yukawa couplings are expressed as modular forms of a complex modulus parameter $\tau$. In this framework, the flavor symmetry is a finite modular group $\Gamma_N$, and all flavor structures arise from modular invariance \cite{kobayashi2018neutrino, feruglio2015pieces, criado2018modular}.

The finite modular group $\Gamma_5$ isomorphic to the alternating group $A_5$ is of particular interest in the construction of realistic lepton flavor models. The group $A_5$ is the smallest non-Abelian simple group, and has five irreducible representations, namely $\mathbf{1}$, $\mathbf{3}$, $\mathbf{3'}$, $\mathbf{4}$ and $\mathbf{5}$. Its extensive representation structure allows great freedom to assign the lepton fields and construct modular-invariant interactions. In particular, the weight-2 modular forms transforming as a quintet representation of $A_5$ provide an interesting framework to generate non-trivial flavor structures. Several works have been dedicated to the consequences of modular $A_5$ symmetry on neutrino masses and lepton mixing, pointing to its capability to reproduce phenomenologically successful neutrino mass matrices \cite{wang2021double, hernandez2022a5, ding2019neutrino, novichkov2019modular, bora2024relic, bora2026connecting, bora2026neutrino, bora2023neutrino}. 

In contrast, the smallness of the active neutrino masses requires an extension of the minimal SM. In this regard, the inverse seesaw (ISS) mechanism offers an attractive possibility by introducing additional neutral fermions that are gauge singlets. Typically the mechanism contains a small lepton number violating mass parameter which naturally suppresses the active neutrino masses and allows the extra neutral fermions to sit at relatively low energy scales. Unlike the conventional high scale seesaw mechanisms, the ISS can accommodate relatively large neutrino Yukawa couplings and possibly observable extra neutral fermions. Thus the ISS mechanism combined with modular flavor symmetry provides an interesting framework to address the flavor structure and the origin of small neutrino masses simultaneously \cite{mohapatra1986neutrino, malinsky2005supersymmetric}.

 Motivated by these considerations, in this work we investigate neutrino masses and lepton mixing using a modular $A_5$ flavor symmetry framework together with the ISS mechanism. We build the model by assigning the lepton fields and extra neutral fermions into appropriate irreducible representations of $A_5$ supplemented by an auxiliary $Z_2 \otimes Z_3$ symmetry to remove unwanted interactions. The flavor dependent Yukawa couplings are given by weight-2 quintet modular forms of level 5, constructed in terms of Dedekind eta-functions. We derive the effective light neutrino mass matrix in the inverse seesaw approximation after the electroweak symmetry breaking. We then perform a numerical analysis by varying the complex modulus parameter $\tau$ and the relevant model couplings, subject to the current $3\sigma$ ranges of neutrino oscillation data and the cosmological constraint on the sum of the absolute neutrino masses \cite{planck2020planck}. Furthermore, we investigate the dependence of the neutrino mixing parameters and the Dirac CP-violating phase on the modulus parameter. Finally, we study the implications of the model for neutrinoless double-beta decay through the correlation between the effective Majorana mass and the lightest active neutrino mass \cite{novichkov2019modular}. 

This paper is structured as follows: In Section \ref{sec: frame}, we introduce the $A_5$ discrete symmetry with inverse seesaw mechanism and discuss the characteristics of the flavor group relevant to constructing the model. Section \ref{num} outlines the allowable range for model parameters based on the constraints imposed by the $3{\sigma}$ range of neutrino oscillation data.  In Section \ref{conc}, we conclude our study and provide numerical results regarding neutrinoless double beta decay within the model.

\section{Framework of the Model}
\label{sec: frame}
To realize the ISS mechanism, the Standard Model (SM) fermion sector is extended by introducing additional gauge-singlet fermionic fields. In the present framework, we introduce a fermion, ($N$), along with an additional gauge-singlet fermion ($S$), which together with the active neutrinos facilitate the generation of small neutrino masses through the ISS mechanism. To explain the observed pattern of lepton masses and mixing, we further impose the finite modular flavor symmetry $A_5$, which is isomorphic to the finite modular group $\Gamma_5$. The group $A_5$ consists of 60 elements and possesses five irreducible representations, namely $1,3,3^\prime,4$ and $5$. 

\begin{table}[h]
\centering
\renewcommand{\arraystretch}{1}
\setlength{\tabcolsep}{7pt}
\begin{tabular}{c|ccccccccc}
\hline
\text{Field} 
& $L$ & $l$ & $H$ & $H'$ & $N$ & $S$ & $\phi$ & $Y^{(2)}$ & $Y^{(4)}$ \\
\hline
$A_5$ 
& $\mathbf{3}$ & $\mathbf{3'}$ & $\mathbf{1}$ & $\mathbf{1}$ 
& $\mathbf{3}$ & $\mathbf{3'}$ & $\mathbf{4}$ & $\mathbf{5}$ & $\mathbf{1},\mathbf{3'},\mathbf{5}$\\
$Z_2$ 
& $-1$ & $1$ & $1$ & $1$ & $1$ & $-1$ & $-1$ & $-1$ & $-1$ \\
$Z_3$ 
& $\omega$ & $1$ & $\omega$ & $1$ & $\omega$ & $\omega$ & $1$ & $1$ & $1$\\
$k_l$ 
& $0$ & $-2$ & $0$ & $0$ & $-2$ & $0$ & $0$ & $2$ & $4$ \\
\hline
\end{tabular}
\caption{Particle content of the model.}
\label{tab:1}
\end{table}

 To ensure the desired structure of the Lagrangian and forbid unwanted interactions, we introduce two additional discrete symmetries, $Z_2$ and $Z_3$, alongside the $A_5$ symmetry. These auxiliary symmetries play an important role in distinguishing the different fermionic and scalar fields and in restricting the allowed interaction terms. Here, $k_l$ denotes the modular weight assigned to the corresponding field, which determines its transformation behaviour under modular transformations. Details on the particle composition and associated charge assignment according to the symmetry group are given in Table \ref{tab:1}. 
 
 \subsection{Charged-Lepton Mass Matrix}
The charged-lepton sector is constructed using modular forms of weight 
$k=4$ under the $A_5$ modular symmetry. The corresponding Yukawa 
interactions are given by
\begin{equation}
\begin{aligned}
-\mathcal{L}_{e} ={}&
\alpha_{1}\left[(\overline{L}l)_{\mathbf{1}}
Y_{\mathbf{1}}^{(4)}\right]_{\mathbf{1}}H
\\
&+\alpha_{2}\left[(\overline{L}l)_{\mathbf{3'}}
Y_{\mathbf{3'}}^{(4)}\right]_{\mathbf{1}}H
\\
&+\alpha_{3}\left[(\overline{L}l)_{\mathbf{5}}
Y_{\mathbf{5}}^{(4)}\right]_{\mathbf{1}}H
+\mathrm{h.c.}
\end{aligned}
\end{equation}
where $\alpha_1$, $\alpha_2$, and $\alpha_3$ are independent 
Yukawa coupling constants, and $Y_{\mathbf{1}}^{(4)}$, 
$Y_{\mathbf{3'}}^{(4)}$, and $Y_{\mathbf{5}}^{(4)}$ denote 
the modular forms transforming as the corresponding irreducible 
representations of $A_5$. After electroweak symmetry breaking, 
the neutral component of $H$ acquires a vacuum expectation value, $\langle H\rangle=
v_d$, generating the charged-lepton mass 
matrix through the above interactions. The charged lepton mass matrix is given as:
\begin{align}
    M_l= v_d \alpha_1
    \Bigg[\begin{pmatrix}
    1 &  0 &  0\\
     0 & 0  &  1\\
 0&  1&   0
    \end{pmatrix} + \frac{\alpha_2}{\alpha_1 }
     \begin{pmatrix}
    1 &  0 &  0\\
     0 & 0  &  1\\
 0&  1&   0
    \end{pmatrix} + \frac{\alpha_3 }{\alpha_1 }
     \begin{pmatrix}
    2 &  0 &  0\\
     0 & 0  &  -1\\
 0&  -1&   0
    \end{pmatrix}\Bigg]
\end{align}
where the three matrix terms correspond to contributions from $Y_1, Y_{3^\prime}$ and $Y_5$ respectively. The relevant product is diagonal \cite{novichkov2019modular}:
\begin{equation}
    M_e M_e^\dagger = v^2_d \alpha^2_1 \text{diag}\bigg( \bigg\lvert 1 + 2\frac{\alpha_3}{\alpha_1} \bigg\rvert^2 , \bigg\lvert 1 - \frac{\alpha_2}{\alpha_1} -\frac{\alpha_3}{\alpha_1} \bigg\rvert^2 , \bigg\lvert 1 + \frac{\alpha_2}{\alpha_1} - \frac{\alpha_3}{\alpha_1}\bigg\rvert^2  \bigg)
\end{equation}

where $\alpha_2/\alpha_1$ and $\alpha_3/\alpha_1$ are complex parameters, and $v_d \alpha_1$ is the overall mass scale factor. To reproduce the charged lepton masses with these parameters one can choose, $v_d \alpha_1 \approx$ 660 MeV, $\alpha_2/\alpha_1 = 1.34$ and $1 + 2\alpha_3/\alpha_1 = -7.7 \times 10^{-4}$ \cite{novichkov2019modular}.

\subsection{Effective neutrino mass matrix}

In the neutrino sector, we employ modular forms of weight \(k=2\) transforming as a quintet of \(A_5\), denoted by \(Y_{\mathbf{5}}^{(2)}(\tau)\). The relevant Yukawa interactions are given by
\begin{equation}
\begin{aligned}
-\mathcal{L}_{\nu} ={}&
g_1\left[(\overline{L}N)_{\mathbf{5}}
Y_{\mathbf{5}}^{(2)}(\tau)\right]_{\mathbf{1}}{H}'
\\
&+g_2\left[(\overline{S}N)_{\mathbf{5}}
Y_{\mathbf{5}}^{(2)}(\tau)\right]_{\mathbf{1}}
+ \mu \overline{S}S
+\mathrm{h.c.},
\end{aligned}
\label{eq:neutrino_lagrangian}
\end{equation}
where \(g_1\) and \(g_2\) are dimensionless Yukawa couplings, and \(N\) and \(S\) denote the right-handed neutrino and additional gauge-singlet fermion fields, respectively. Here, $\mu$ represents the small lepton-number-violating parameter.

The smallness of the light-neutrino masses is naturally explained by the small lepton-number-violating parameter \(\mu\), which allows the right-handed neutrinos to remain at the TeV scale while accommodating sub-eV light-neutrino masses. In the limit \(\mu\rightarrow 0\), lepton number is restored, making the smallness of this parameter technically natural.

In the neutrino sector, we use the weight-2 modular forms transforming as a quintet of \(A_5\), denoted by \(Y_{\mathbf 5}^{(2)}(\tau)\).
After applying $A_5$ and the electroweak symmetry breaking, the above mentioned Lagrangian can be used to derive the mass matrices related to the neutrino sector. The small scale $M_{S}$ is the basic assumption of the ISS theory which guaranties small neutrino masses.  The ISS model is a TeV-scale seesaw model compatible with light neutrino masses of order sub-eV while keeping heavy neutrinos as light as a TeV and Dirac masses as large as charged lepton masses.
 \begin{equation}
 M_{\nu N}=        \begin{pmatrix} 
    2 g_1 Y_1 H & -\sqrt{3} g_1 Y_5 H & \sqrt{3}g_1 Y_2 H \\
   -\sqrt{3}g_1Y_5 H  &  \sqrt{6}g_1Y_4 H  & -g_1 Y_1 H \\
    -\sqrt{3}g_1 Y_2 H  & -g_1 Y_1 H &   \sqrt{6}g_1 Y_3 H 
    \end{pmatrix}
   \end{equation} 

\begin{equation}
M_{NS}=    \begin{pmatrix}
     2 g_2 Y_1 & -\sqrt{3}  g_2 Y_5 & \sqrt{3}  g_2  Y_2\\
    -\sqrt{3}  g_2  Y_5 &  \sqrt{6}  g_2  Y_4 & -  g_2 Y_1\\
    -\sqrt{3} g_2 Y_2 & - g_2 Y_1 &  \sqrt{6} g_2 Y_3
    \end{pmatrix}
\end{equation}

   \begin{equation}    
M_{S}= \begin{pmatrix}
     \mu & 0 & 0\\
    0 &  0 & \mu\\
    0 & \mu &   0
    \end{pmatrix} 
\end{equation}
Since the model has symmetry breaking terms as well as invariant terms, the model parameters follows the ISS hierarchy
\begin{equation*}
M_S  << M_{\nu N} <<   M_{NS}
\end{equation*}
The light neutrino mass matrix can be obtained in seesaw approximation as
\begin{equation}
  m_\nu  = 
   \begin{pmatrix}
       M_{\nu N} & 0 
   \end{pmatrix} \begin{pmatrix}
     0 & M_{NS}\\
    M^T_{NS}   & M_{S}
    \end{pmatrix}^{-1}  
    \begin{pmatrix}
        M^{T}_{\nu N}\\
        0
    \end{pmatrix}
\end{equation}
Assuming one generation, this leads to the light neutrino mass formula
\begin{equation}\label{eq8}
 m_{\nu} \approx  M_{\nu N} M^{-1}_{NS} M_{S} (M^T_{NS})^{-1} M^T_{\nu N}    
\end{equation} 
The resultant mass matrix from Eq.(\ref{eq8})

\begin{equation}
   m_\nu =  H^2\mu 
\begin{pmatrix}

\dfrac{2\, g_1\,  \mathcal{A}}{g_2 \, \mathcal{F}}
&
-\dfrac{6\, g_1\, \mathcal{B}}{ g_2\, \mathcal{F}}
&
-\dfrac{6 \, g_1\, \mathcal{C}}{g_2\, \mathcal{F}}
\\[10pt]

-\dfrac{6 \, g_1\, \mathcal{B}}{g_2\,\mathcal{F}}
&
0
&
\dfrac{2 \, g_1\, \mathcal{D}}{g_2\, \mathcal{F}}
\\[10pt]

-\dfrac{6 \, g_1\, \mathcal{C}}{g_2\, \mathcal{F}}
&
\dfrac{2 \, g_1\, \mathcal{D}}{g_2\, \mathcal{F}}
&
\dfrac{12 \, g_1\, \mathcal{E}}{g_2\, \mathcal{F}}
\end{pmatrix}
\end{equation}
The effective neutrino mass matrix obtained from the modular
$A_5$ symmetry can be written in the form
\begin{equation}
m_\nu = m_0\,\widehat{m}_\nu,
\end{equation}
where $m_0$ represents an overall mass scale containing the
electroweak symmetry-breaking scale and the cutoff scale. The dimensionless matrix
$\widehat{m}_\nu$ contains the flavor structure determined by the
modular forms $Y_i(\tau)$, $g_1$ and $g_2$.

Since an overall complex phase of $m_0$ does not affect the neutrino
mixing matrix, it can be removed by an appropriate field rephasing.
Furthermore, for the determination of the mixing angles and the
Dirac CP phase, the overall normalization of $m_\nu$ is irrelevant.
We therefore work with the dimensionless flavor matrix
$\widehat{m}_\nu$ in the numerical analysis. The overall magnitude of
$m_0$, however, is retained when determining the absolute neutrino
mass scale  \cite{lei2020minimally}.

\begin{align}
\mathcal{A}
&=
2Y_1^{6}
-12Y_1^{4}(2Y_3Y_4+Y_2Y_5)
+18Y_1^{2}\big(
4Y_3^{2}Y_4^{2}
+4Y_2Y_3Y_4Y_5
-3Y_2^{2}Y_5^{2}
\big)
\nonumber\\
&\quad
+6\sqrt{6}Y_1^{3}(9Y_2^{2}Y_4+Y_3Y_5^{2})
-18\sqrt{6}Y_1\big(
2Y_2^{2}Y_3Y_4^{2}
+5Y_2^{3}Y_4Y_5
+2Y_3^{2}Y_4Y_5^{2}
+Y_2Y_3Y_5^{3}
\big)
\nonumber\\
&\quad
+27\big(
Y_2^{4}Y_4^{2}
+2Y_2^{2}Y_3Y_4Y_5^{2}
+4Y_2^{3}Y_5^{3}
+Y_3^{2}Y_5^{4}
\big).
\label{eq:A}\\
\mathcal{B}
&=
Y_2 \big(4\sqrt{2}Y_1^{4}Y_4
-24\sqrt{2}Y_1^{2}Y_3Y_4^{2}
-2\sqrt{3}Y_1^{3}Y_5^{2}
\nonumber\\
&\quad
-12\sqrt{3}Y_1Y_4
\big(
Y_2^{2}Y_4-2Y_3Y_5^{2}
\big)
+9\sqrt{2}Y_5^{2}
\big(
Y_2^{2}Y_4-Y_3Y_5^{2}
\big)\big).
\label{eq:B}\\
\mathcal{C}
&=
Y_2\big(2\sqrt{3}Y_1^{5}
-16\sqrt{3}Y_1^{3}Y_3Y_4
+12\sqrt{3}Y_1\big(
2Y_3^{2}Y_4^{2}
+4Y_2Y_3Y_4Y_5
-Y_2^{2}Y_5^{2}
\big)\big)
\nonumber\\
&\quad
+3\sqrt{2}Y_1^{2}(7Y_2^{2}Y_4+3Y_3Y_5^{2})
-9\sqrt{2}\big(
2Y_2^{2}Y_3Y_4^{2}
+Y_2^{3}Y_4Y_5
+2Y_3^{2}Y_4Y_5^{2}
+3Y_2Y_3Y_5^{3}
\big).
\label{eq:C}\\
\mathcal{D}
&=
2Y_1^{6}
-27Y_2^{4}Y_4^{2}
+6\sqrt{6}Y_1^{3}Y_3Y_5^{2}
+27Y_3^{2}Y_5^{4}
\nonumber\\
&\quad
+36Y_1^{2}Y_3Y_4(2Y_3Y_4-Y_2Y_5)
+6Y_1^{4}(-4Y_3Y_4+Y_2Y_5)
\nonumber\\
&\quad
+9\sqrt{6}Y_1Y_5
\big(
-Y_2^{3}Y_4
-4Y_3^{2}Y_4Y_5
+Y_2Y_3Y_5^{2}
\big).
\label{eq:D}\\
\mathcal{E}
&=
Y_2\big(3Y_1^{4}Y_2
+2\sqrt{6}Y_1^{3}Y_3Y_5
+6Y_1^{2}Y_2(-4Y_3Y_4+Y_2Y_5)
\nonumber\\
&\quad
+3\sqrt{6}Y_1
\big(
Y_2^{3}Y_4
-4Y_3^{2}Y_4Y_5
+3Y_2Y_3Y_5^{2}
\big)
\nonumber\\
&\quad
+18Y_3
\big(
2Y_2Y_3Y_4^{2}
+Y_2^{2}Y_4Y_5
+Y_3Y_5^{3}
\big)\big).
\label{eq:E}\\
\mathcal{F}
&=
\big(
2Y_1^{3}
-12Y_1Y_3Y_4
+3\sqrt{6}\big(-Y_2^{2}Y_4+Y_3Y_5^{2}\big)
\big)^{2}.
\label{eq:denominator}
\end{align}

\section{Numerical Analysis} 
\label{num}
  \noindent 
  The quantities $Y_1, Y_2, Y_3, Y_4 $ and $Y_5$
 entering the neutrino mass matrix are modular forms of fixed weight and transform nontrivially under the modular group. Consequently, they are not independent parameters but are completely determined by the modulus $\tau$. Hence, the neutrino sector effectively depends on a single complex parameter $\tau$, rather than five independent couplings. The
mass matrix in Eq.(\ref{eq8}) gives the effective neutrino mass
matrix in terms of the model complex parameters $\tau$, $g_1$, and
$g_2$. We find the values of the model parameters by fitting the model to the current neutrino oscillation data.  We
use the 3$\sigma$ interval for the neutrino oscillation parameters
 $\theta_{12}, \theta_{23}, \theta_{13}, \Delta m^2_{21}
, \Delta m^2_{31}$ and $ \delta_{CP}$ as presented in Table \ref{tab:2}. A
further constraint on the model parameters was applied on
the sum of absolute neutrino masses	from the cosmological bound $\sum_{i} m_i < 0.12 eV$. In our analysis, the three complex parameters of the model
are treated as free parameters and are allowed to run over the
following ranges of amplitude and phases: 
$\lvert \tau_{real} \rvert \in [0, 0.3] eV $, $\lvert g_1 \rvert \in [0, 10^{-1}] eV$, $\lvert g_2 \rvert \in [0, 10^{-3}] eV$,
$ \tau_{img} \in [-\pi , \pi]$,
 $\phi_{g1} \in [-\pi , \pi]$ and $\phi_{g2} \in [-\pi , \pi]$.\\
 The neutrino mass matrix $m_\nu$ is diagonalized by the PMNS matrix $U$ as follow \cite{lei2020minimally}:
\begin{equation}
    \label{eq15}
    U^\dagger m_\nu U^* = \textrm{diag(}m_1, m_2, m_3 \textrm{)}
\end{equation}
 We numerically calculated $U$ using the relation $U^\dagger M_\nu U = \textrm{diag(}m_1^2, m_2^2, m_3^2 \textrm{)}$, where $M_\nu = m_\nu m^{\dagger}_\nu$. The neutrino oscillation parameters $\theta_{12}$, $\theta_{13}$, $\theta_{23}$ and $\delta$ can be obtained from $U$ as 
\begin{equation}
    \label{eq:13}
    s_{12}^2 = \frac{\lvert U_{12}\rvert ^2}{1 - \lvert U_{13}\rvert ^2}, ~~~~~~ s_{13}^2 = \lvert U_{13}\rvert ^2, ~~~~~~ s_{23}^2 = \frac{\lvert U_{23}\rvert ^2}{1 - \lvert U_{13}\rvert ^2}
\end{equation}
and $\delta$ may be given by
\begin{equation}
    \label{eq17}
    \delta = \textrm{sin}^{-1}\left(\frac{8 \, \textrm{Im(}h_{12}h_{23}h_{31}\textrm{)}}{P}\right)
\end{equation}
with 
\begin{equation}
    \label{eq18}
     P = (m_2^2-m_1^2)(m_3^2-m_2^2)(m_3^2-m_1^2)\sin 2\theta_{12} \sin 2\theta_{23} \sin 2\theta_{13} \cos \theta_{13}
\end{equation}

\begin{table}[H]
\centering
\renewcommand{\arraystretch}{1}
\setlength{\tabcolsep}{8pt}
\begin{tabular}{lcc}
\hline
\textbf{Parameter} & \textbf{NH (3$\sigma$)} & \textbf{IH (3$\sigma$)} \\
\hline
$\Delta m^2_{21}\,[10^{-5}\,\mathrm{eV}^2]$
& $7.236 \rightarrow 7.823$
& $7.236 \rightarrow 7.822$ \\

$\Delta m^2_{31}\,[10^{-3}\,\mathrm{eV}^2]$
& $2.454 \rightarrow 2.592$
& $-2.569 \rightarrow -2.430$ \\

$\sin^2\theta_{12}$
& $0.2893 \rightarrow 0.3295$
& $0.2893 \rightarrow 0.3295$ \\

$\sin^2\theta_{13}$
& $0.02070 \rightarrow 0.02420$
& $0.02091 \rightarrow 0.02433$ \\

$\sin^2\theta_{23}$
& $0.432 \rightarrow 0.587$
& $0.437 \rightarrow 0.590$ \\

$\delta_{CP}\,[^\circ]$
& $114 \rightarrow 405$
& $202 \rightarrow 347$ \\
\hline
\end{tabular}
\caption{Neutrino oscillation parameters at $3\sigma$ confidence level
from NuFIT 6.1 (2025)~\cite{esteban2025nufit}.}
\label{tab:2}
\end{table}

We adjusted the modified $\Delta(54)$ model to suit the experimental data by minimizing the ensuing $\chi^2$ function in order to evaluate how the neutrino mixing parameters contrast with the most current experimental data.
\begin{equation}
	\label{eq19}
	\chi^2 = \sum_{i}\left(\frac{\lambda_i^{model} - \lambda_i^{expt}}{\Delta \lambda_i}\right)^2,
\end{equation}
where $\lambda_i^{model}$ is the $i^{th}$ observable predicted by the model, $\lambda_i^{expt}$ stands for  $i^{th}$ experimental best-fit value and $\Delta \lambda_i$ is the 1$\sigma$ range of the observable. We obtain in the normal
hierarchy (NH) $\chi^2_{min} \approx 1.48$, indicating a good description of the NH data.\\

\begin{figure}[t]
    \centering
    \includegraphics[width=1\linewidth]{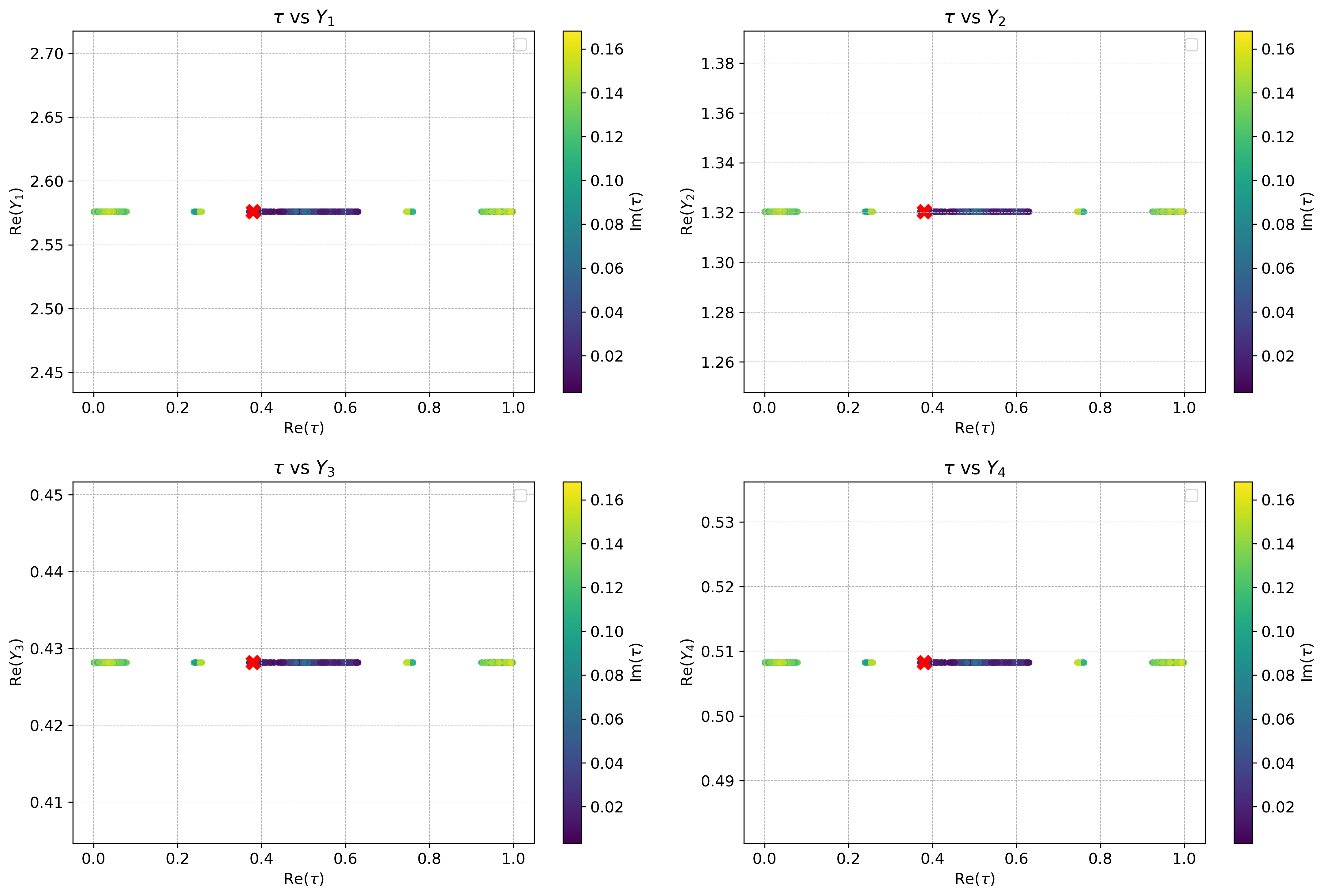}
    \caption{Scatter plots showing the variation of the real parts of the  Yukawa couplings, $\mathrm{Re}(Y_i)$ with $\mathrm{Re}(\tau)$. The colour scale represents $\mathrm{Im}(\tau)$. Best fit value is shown by the red marker x.}
    \label{fig:1}
\end{figure}

Figure~\ref{fig:1} illustrates the variation of the real parts of the Yukawa couplings as functions of \(\mathrm{Re}(\tau)\). The colour gradient represents the corresponding values of \(\mathrm{Im}(\tau)\), providing a two-dimensional representation of the dependence of these couplings on the complex modulus parameter \(\tau\). These scatter plots show how the Yukawa couplings vary across the considered parameter space, with each point corresponding to a valid parameter configuration within the specified range. Such correlations are useful for examining the allowed parameter space and identifying the regions that yield phenomenologically viable values of the model parameters. The best-fit values for $\tau$ is $0.1 + 0.1 i$ as shown in Fig.\ref{fig:1}. Best fit values for $g_1$ and $g_2$ are $0.03667$ and $0.132$ respectively.

\begin{figure}[t]
    \centering
    \includegraphics[width=1\linewidth]{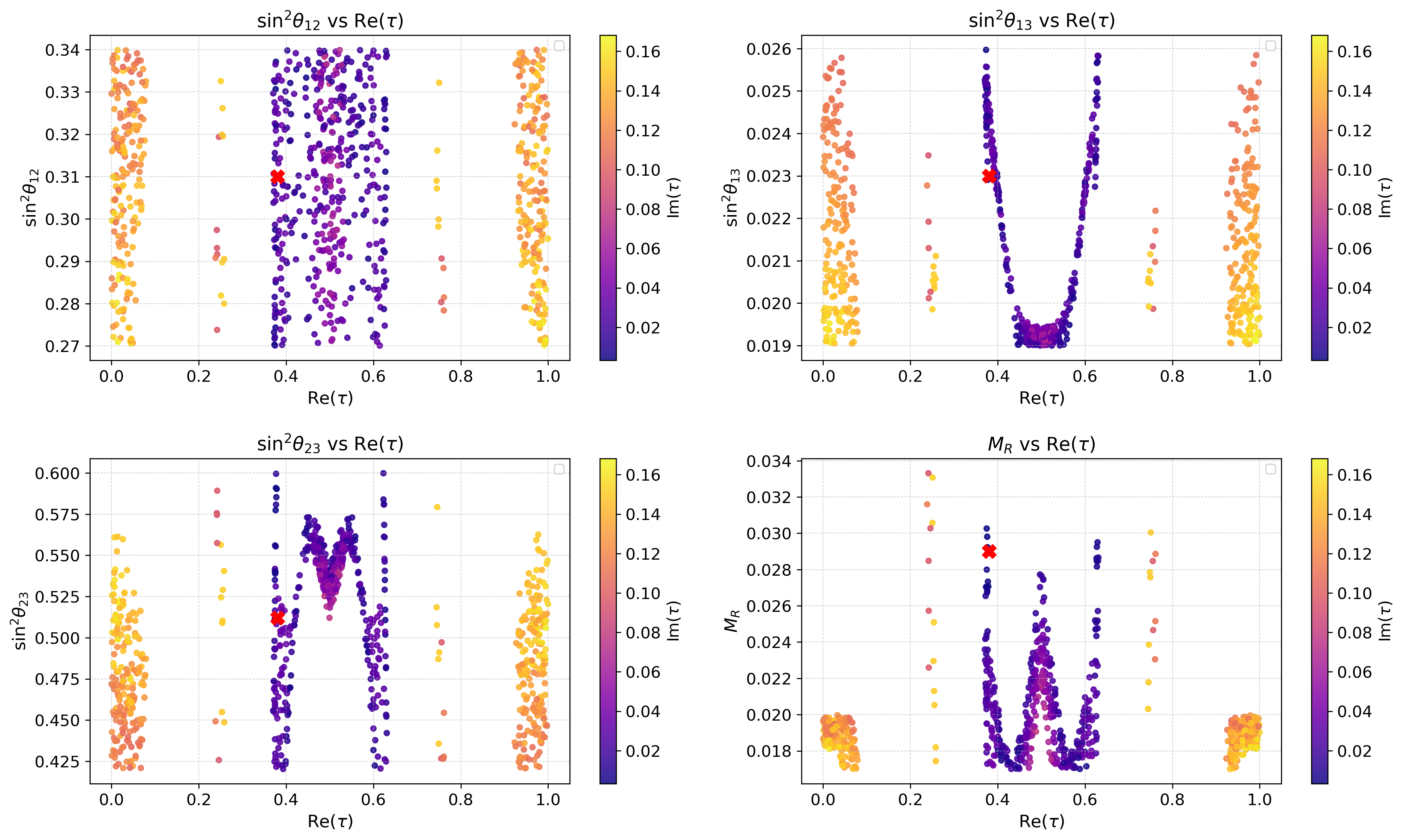}
    \caption{Scatter plots showing the variation of the neutrino mixing parameters, $\sin^2\theta_{12}$, $\sin^2\theta_{13}$, $\sin^2\theta_{23}$, and the heavy Majorana mass parameter $M_R$, as functions of $\mathrm{Re}(\tau)$. The colour scale represents $\mathrm{Im}(\tau)$. Best fit value is shown by the red marker x.}
    \label{fig:2}
\end{figure}

Figure~\ref{fig:2} shows the variation of the three neutrino mixing parameters, $\sin^2\theta_{12}$, $\sin^2\theta_{13}$, and $\sin^2\theta_{23}$, along with the parameter $M_R$, which represents the ratio of the neutrino mass-squared differences ($\Delta m^2_{21}/\Delta m^2_{31}$), as functions of $\mathrm{Re}(\tau)$. The colour gradient represents the corresponding values of $\mathrm{Im}(\tau)$, thereby illustrating the dependence of these observables on the complex modulus parameter $\tau$. The scatter distributions provide a visualization of the allowed parameter space and demonstrate how the neutrino mixing parameters and $M_R$ vary with the real and imaginary components of $\tau$. These correlations help identify the regions of the complex mod ulus parameter space that are compatible with the phenomenological constraints of the model. Best-fit values for
the neutrino oscillation parameters are: $\sin^2\theta_{12} = 0.31940$, $\sin^2 \theta_{13} = 0.02394$, $\sin^2 \theta_{23} =  0.51231 $. The best-fit values for other parameters, such as  $M_R$ is 0.029, are correspond to the $\chi^2$-minimum.

\begin{figure}[h!]
    \centering
    \includegraphics[width=0.8\linewidth]{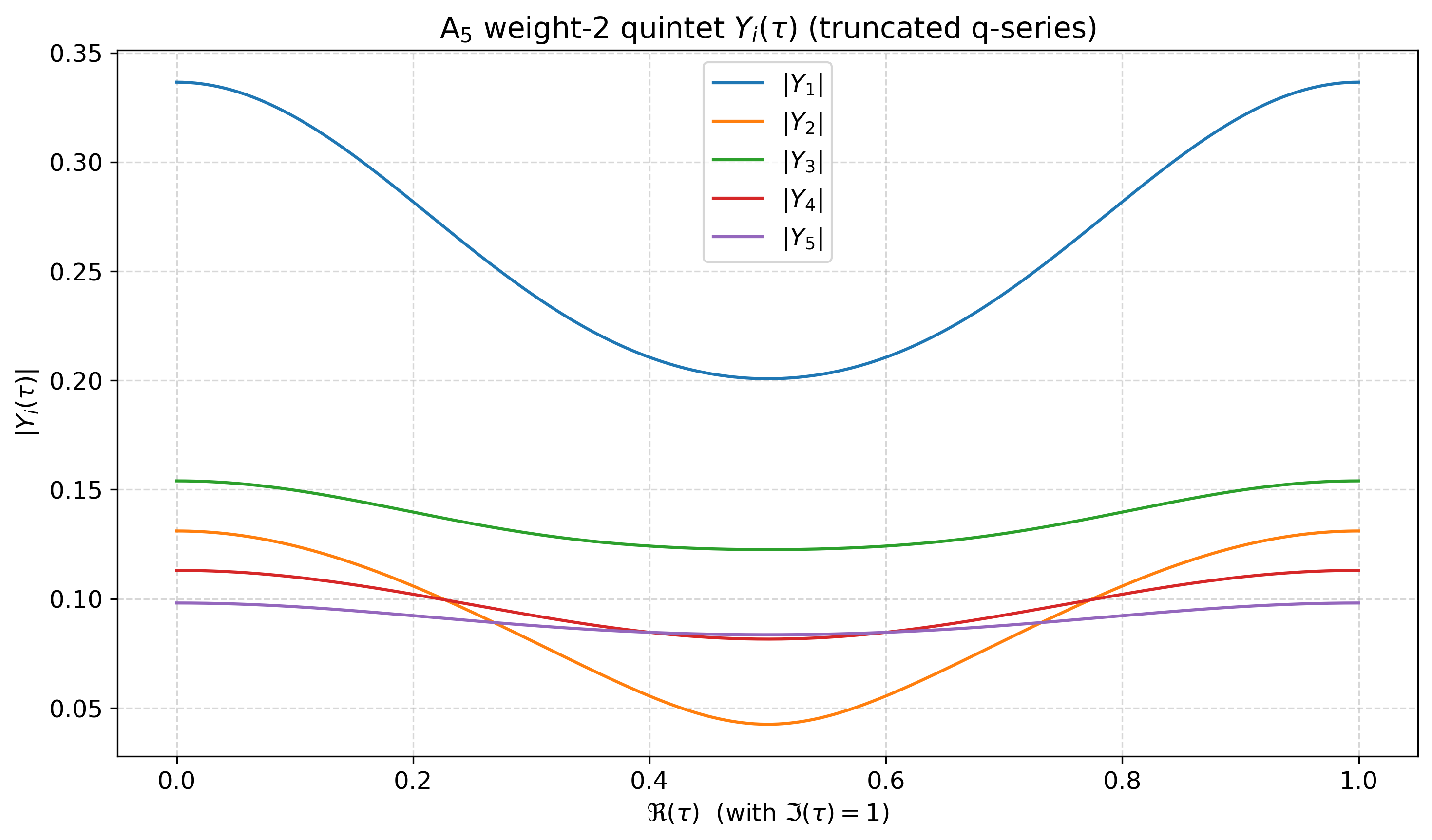}
    \caption{{Magnitudes of the five components of the weight-2 $A_5$ modular-form quintet, $|Y_i(\tau)|$ ($i=1,\ldots,5$), as functions of $\mathrm{Re}(\tau)$, with fixed $\mathrm{Im}(\tau)=0.5$. The modular forms are evaluated using the truncated $q$-expansions.}}
    \label{fig:3}
\end{figure}

The variation of the absolute values of the five components of the weight-2 quintet modular forms \(Y_i(\tau)\) of the \(A_5\) modular symmetry is illustrated as a function of \(\mathrm{Re}(\tau)\), with \(\mathrm{Im}(\tau)=0.5\) kept fixed. The modular forms are evaluated using the truncated \(q\)-expansions following Novichkov, Penedo, and Titov (2018) \cite{novichkov2019modular}. The plot shows that the five components exhibit distinct behaviours as \(\mathrm{Re}(\tau)\) varies, reflecting their different leading powers and coefficients in the \(q\)-expansion. In particular, the variation of each component highlights the non-trivial dependence of the modular forms on the complex modulus parameter, while their different magnitudes and profiles demonstrate the characteristic structure of the \(A_5\) quintet representation. Since the modular forms determine the flavor-dependent Yukawa couplings in the model, their behaviour directly influences the structure of the neutrino mass matrix and, consequently, the resulting neutrino mass spectrum and mixing observables. Thus, this plot provides a useful illustration of how the underlying modular symmetry controls the flavor structure of the neutrino sector through a single complex modulus parameter.

\begin{figure}[h]
    \centering
    \includegraphics[width=1\linewidth]{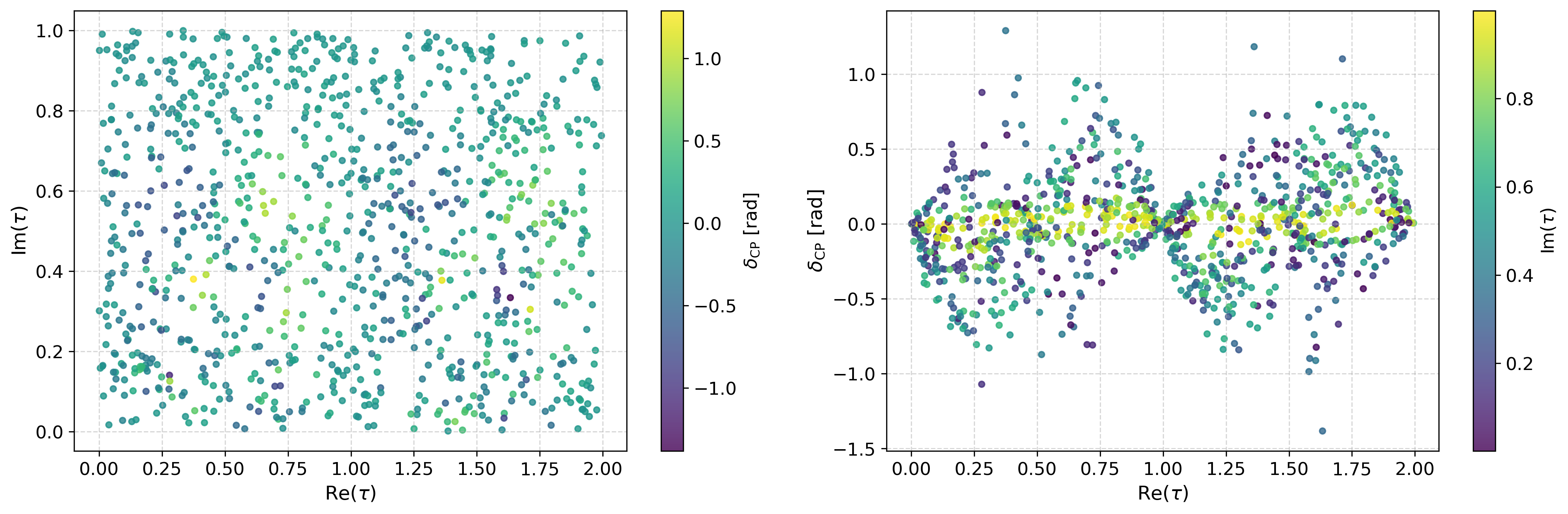}
    \caption{Scatter plots showing the distribution of the Dirac CP-violating phase $\delta_{\mathrm{CP}}$ in the complex $\tau$ plane (left panel) and its variation with $\mathrm{Re}(\tau)$ (right panel). The colour gradients represent $\delta_{\mathrm{CP}}$ and $\mathrm{Im}(\tau)$ in the left and right panels, respectively, illustrating the correlations between the CP-violating phase and the modulus parameter $\tau$ within the allowed parameter space.}
    \label{fig:4}
\end{figure}

\section {Neutrinoless double beta decay}
One of the most important processes in neutrino physics is the neutrinoless double-beta decay ($0\nu\beta\beta$) . The observation of $0\nu\beta\beta$ would provide evidence for the Majorana nature of neutrinos and the violation of lepton number conservation. The decay rate in the standard light-neutrino exchange mechanism is determined by the effective Majorana mass, $\rvert m_{ee} \lvert$, which depends on the absolute neutrino mass scale, the leptonic mixing angles and the Majorana CP-violating phases. The effective Majorana mass can be written as
\begin{equation}
\lvert m_{ee}\rvert =
\left|\sum_{i=1}^{3} U_{ei}^{2}m_i\right|,
\end{equation}
where \(U_{ei}\) denotes the elements of the first row of the Pontecorvo--Maki--Nakagawa--Sakata (PMNS) mixing matrix, and \(m_i\) are the light neutrino mass eigenvalues. The effective mass therefore provides an important link between neutrino oscillation parameters and the absolute neutrino mass spectrum \cite{deppisch2012neutrinoless}.

The light neutrino mass matrix, \(m_\nu\), is related to the neutrino mass eigenvalues through the PMNS mixing matrix as
\begin{equation}
m_\nu=U_{\rm PMNS}M^{(\rm diag)}_\nu U^T_{\rm PMNS},
\end{equation}
where
\begin{equation}
M^{(\rm diag)}_\nu=\mathrm{diag}(m_1,m_2,m_3).
\end{equation}
The effective Majorana mass depends in general on the mixing angles $\theta_{12}$ and $\theta_{13}$, and on two extra Majorana phases, $\alpha$ and $\beta$. These phases do not influence the probabilities of neutrino oscillations, but they are important to determine the magnitude of the effective Majorana mass because of possible constructive or destructive interference among the individual neutrino mass contributions. In the standard parametrization of the PMNS matrix, the effective Majorana mass can be written as \cite{bora2024majorana, bora2023neutrino}
\begin{equation}
\lvert m_{ee}\rvert =
\left|
m_1 c_{12}^{2}c_{13}^{2}
+m_2 s_{12}^{2}c_{13}^{2}e^{2i\alpha}
+m_3 s_{13}^{2}e^{2i\beta}
\right|
\end{equation}
where \(c_{ij}=\cos\theta_{ij}\) and \(s_{ij}=\sin\theta_{ij}\). The allowed range of \(\lvert m_{ee}\rvert\) is consequently determined by the neutrino mass ordering, the lightest neutrino mass and the values of the Majorana phases. In the present framework, we investigate the correlation between the effective Majorana mass and the lightest active neutrino mass to examine the phenomenological implications of the model for neutrinoless double-beta decay. The resulting predictions can be compared with the existing experimental constraints and the projected sensitivities of upcoming experiments, thereby providing an additional avenue to test the viability of the proposed neutrino mass model.
\begin{figure}
    \centering
    \includegraphics[width=0.8\linewidth]{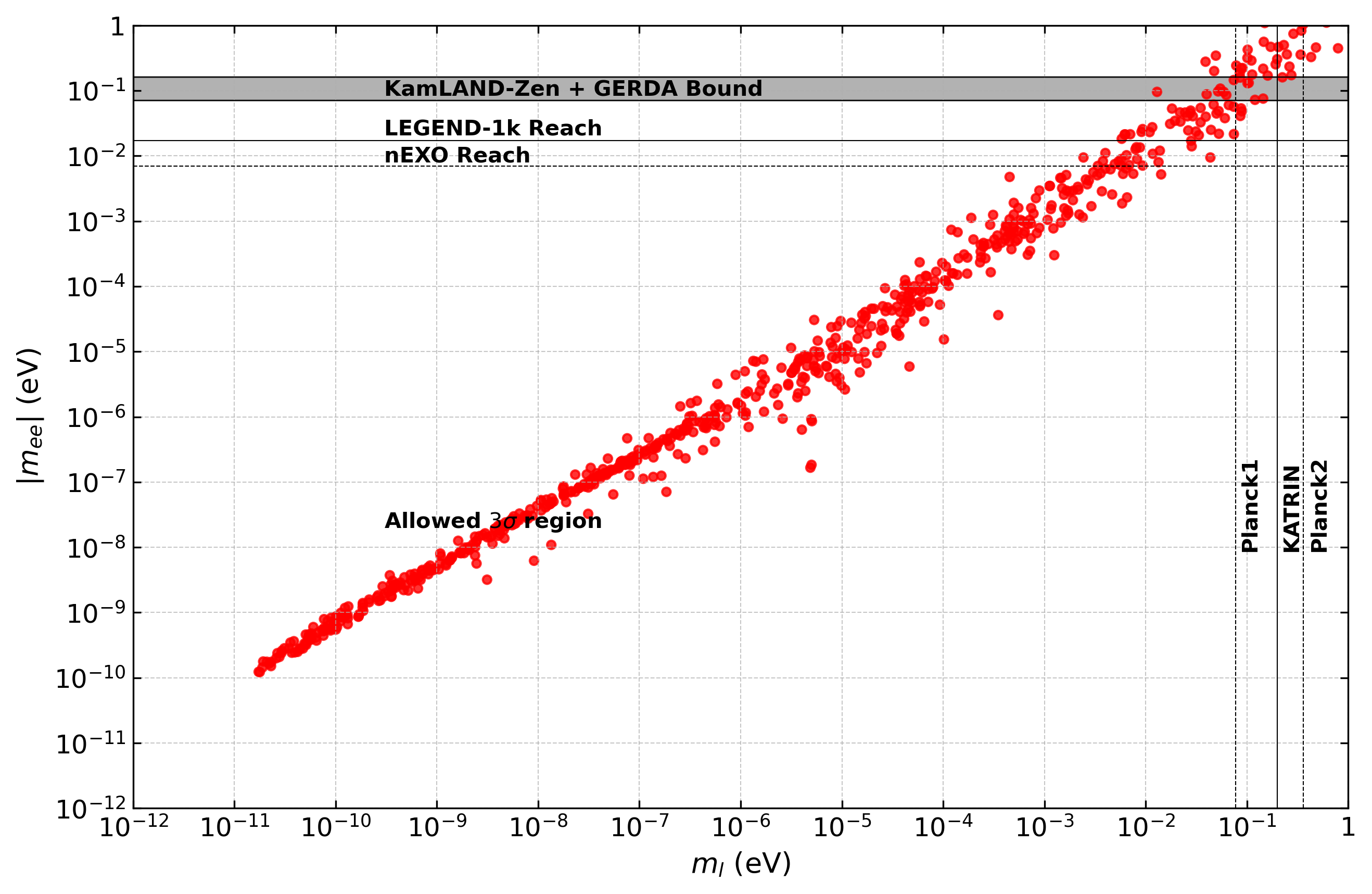}
    \caption{Effective Majorana mass \(|m_{ee}|\) as a function of the lightest active neutrino mass \(m_l\). The shaded region and horizontal and vertical lines indicate the adopted experimental sensitivity limits and cosmological constraints from neutrinoless double-beta decay, KATRIN, and Planck.}
    \label{fig:5}
\end{figure}

\section{Conclusion}
In this work, we have explored neutrino masses and lepton mixing within the framework of a modular \(A_5\) flavor symmetry embedded in the inverse seesaw mechanism. By employing modular forms of level 5, we have constructed the neutrino mass matrix without introducing additional flavon fields, thereby providing a systematic and economical description of the lepton flavor structure. The inverse seesaw framework allows the generation of naturally small active neutrino masses while accommodating comparatively low-scale additional neutral fermions.

We have performed a numerical analysis of the model by varying the complex modulus parameter \(\tau\) and the relevant coupling parameters, subject to the current \(3\sigma\) ranges of neutrino oscillation data and the cosmological constraint on the sum of the absolute neutrino masses. Our numerical results demonstrate that the model successfully accommodates the observed neutrino oscillation parameters in the normal mass ordering. In particular, the minimum chi-squared value, \(\chi_{\min}^{2}\simeq 1.48\), indicates a good agreement with the experimental data. The corresponding best-fit values, \(\sin^{2}\theta_{12}=0.31940\), \(\sin^{2}\theta_{13}=0.02394\) and \(\sin^{2}\theta_{23}=0.51231\), lie within the respective allowed experimental ranges. Furthermore, the ratio of the neutrino mass-squared differences is found to be \(M_R\simeq 0.029\) at the best-fit point.

The dependence of the modular Yukawa couplings and neutrino mixing observables on the complex modulus parameter provides useful insights into the allowed parameter space of the model. In particular, the correlations between the real and imaginary components of \(\tau\) and the mixing parameters illustrate how the modular symmetry governs the resulting lepton flavour structure. The predicted distribution of the Dirac CP-violating phase further provides a framework for investigating the CP properties of the neutrino sector.

We have also examined the implications of the model for neutrinoless double-beta decay through the effective Majorana mass \(|m_{ee}|\). The correlation between \(|m_{ee}|\) and the lightest active neutrino mass \(m_l\) provides an important connection between the neutrino mass spectrum and the possibility of observing lepton-number violation. The resulting parameter space can be confronted with existing experimental constraints and the projected sensitivities of future neutrinoless double-beta decay experiments, including LEGEND and nEXO. These predictions offer a potential avenue for testing the phenomenological viability of the proposed framework.

Overall, the present analysis demonstrates that modular \(A_5\) symmetry combined with the inverse seesaw mechanism provides a viable framework for understanding the observed pattern of neutrino masses and lepton mixing. The model establishes correlations among the modular parameter, neutrino oscillation observables, CP violation, and the effective Majorana mass, making it potentially testable through future neutrino experiments. Further investigations incorporating a more detailed analysis of the heavy neutral fermion spectrum and additional phenomenological constraints would be worthwhile to explore the broader implications of this framework.
\label{conc}

 \section*{Appendix}
 \subsection*{A.1 \quad Character table of $A_5$}
The alternating group \(A_5\) is a finite non-Abelian simple group of order 60, containing five conjugacy classes and five inequivalent irreducible representations. The irreducible representations are denoted by \(\mathbf{1}\), \(\mathbf{3}\), \(\mathbf{3'}\), \(\mathbf{4}\), and \(\mathbf{5}\). The character table of \(A_5\) is given by \cite{ishimori2010non}

\begin{equation}
\begin{array}{c|ccccc}
A_5 & C_1 & C_2 & C_3 & C_4 & C_5\\
\hline
\text{Class size} & 1 & 15 & 20 & 12 & 12\\
\text{Element order} & 1 & 2 & 3 & 5 & 5\\
\hline
\mathbf{1} & 1 & 1 & 1 & 1 & 1\\
\mathbf{3} & 3 & -1 & 0 &
\frac{1+\sqrt{5}}{2} &
\frac{1-\sqrt{5}}{2}\\
\mathbf{3'} & 3 & -1 & 0 &
\frac{1-\sqrt{5}}{2} &
\frac{1+\sqrt{5}}{2}\\
\mathbf{4} & 4 & 0 & 1 & -1 & -1\\
\mathbf{5} & 5 & 1 & -1 & 0 & 0
\end{array}
\end{equation}

Here, \(C_1,C_2,C_3,C_4\), and \(C_5\) denote the five conjugacy classes of \(A_5\). The two inequivalent three-dimensional representations, \(\mathbf{3}\) and \(\mathbf{3'}\), differ in their characters under the two conjugacy classes of order five. The character values involve the golden ratio, \(\phi=(1+\sqrt{5})/2\), reflecting the characteristic algebraic structure of the group. The dimensions of the irreducible representations satisfy the completeness relation
\begin{equation}
1^2+3^2+3^2+4^2+5^2=60,
\end{equation}
which is consistent with the order of the group \cite{ishimori2010non}.

  \subsection*{A.2 \quad Multiplication of $A_5$}
\begin{align*}
\mathbf{1}\otimes R &= R\otimes\mathbf{1}=R,\\
\mathbf{3}\otimes\mathbf{3}
&=\mathbf{1}\oplus\mathbf{3}\oplus\mathbf{5},\\
\mathbf{3'}\otimes\mathbf{3'}
&=\mathbf{1}\oplus\mathbf{3'}\oplus\mathbf{5},\\
\mathbf{3}\otimes\mathbf{3'}
&=\mathbf{4}\oplus\mathbf{5},\\
\mathbf{3}\otimes\mathbf{4}
&=\mathbf{3'}\oplus\mathbf{4}\oplus\mathbf{5},\\
\mathbf{3'}\otimes\mathbf{4}
&=\mathbf{3}\oplus\mathbf{4}\oplus\mathbf{5},\\
\mathbf{3}\otimes\mathbf{5}
&=\mathbf{3}\oplus\mathbf{3'}\oplus
\mathbf{4}\oplus\mathbf{5},\\
\mathbf{3'}\otimes\mathbf{5}
&=\mathbf{3}\oplus\mathbf{3'}\oplus
\mathbf{4}\oplus\mathbf{5},\\
\mathbf{4}\otimes\mathbf{4}
&=\mathbf{1}\oplus\mathbf{3}\oplus
\mathbf{3'}\oplus\mathbf{4}\oplus\mathbf{5},\\
\mathbf{4}\otimes\mathbf{5}
&=\mathbf{3}\oplus\mathbf{3'}\oplus
\mathbf{4}\oplus\mathbf{5}\oplus\mathbf{5},\\
\mathbf{5}\otimes\mathbf{5}
&=\mathbf{1}\oplus\mathbf{3}\oplus
\mathbf{3'}\oplus\mathbf{4}\oplus
\mathbf{4}\oplus\mathbf{5}\oplus\mathbf{5}.
\end{align*}

Here, \(R\) denotes any irreducible representation of \(A_5\), while \(\oplus\) represents the direct sum of irreducible representations. These multiplication rules satisfy the dimensional consistency condition for each tensor product. They provide the basic group theoretical relations required for constructing \(A_5\)-invariant terms in the Lagrangian and determining the allowed combinations of fermion fields and modular forms \cite{ishimori2010non}.

\bibliographystyle{naturemag} 
\bibliography{references}

\end{document}